\documentclass[conference]{IEEEtran}
\IEEEoverridecommandlockouts
\usepackage{cite}
\usepackage{amsmath,amssymb,amsfonts}
\usepackage{algorithmic}
\usepackage{graphicx}
\usepackage[caption=false,font=footnotesize]{subfig}
\usepackage{textcomp}
\usepackage{xcolor}
\usepackage{booktabs}
\usepackage{cite}
\usepackage{amsmath,amssymb,amsfonts}
\usepackage{graphicx}
\usepackage{hyperref}
\hypersetup{colorlinks,linkcolor={blue},citecolor={blue},urlcolor={black}}
\usepackage{textcomp}
\usepackage{xcolor}
\usepackage{booktabs}
\usepackage{multirow}
\usepackage{algorithm}
\usepackage{algorithmic}
\usepackage{pifont}
\usepackage[dvipsnames]{xcolor}
\usepackage[caption=false,font=footnotesize]{subfig}
\usepackage{adjustbox}
\usepackage{tikz}
\usepackage{dblfloatfix}
\usepackage[most]{tcolorbox}
\usepackage{fancyhdr}
\usepackage{tabularx}
\usepackage{makecell}
\newcommand{\blzs}{\textsuperscript{$\blacklozenge$}}
\newcommand{\nlbs}{\textsuperscript{$\nabla$}}

\newcommand*\circled[1]{\tikz[baseline=(char.base)]{
            \node[shape=circle,draw,inner sep=1.1pt] (char) {#1};}}

\newcommand*\circledsmall[1]{\tikz[baseline=(char.base)]{
            \node[shape=circle,draw,inner sep=0.5pt] (char) {#1};}}

\newcommand{\cellguard}{{CELLGUARD}}

\usepackage{fancyhdr}
\fancypagestyle{firstpage}{

\fancyfoot[C]{\small{\textcolor{blue}{This paper has been accepted for publication at Design, Automation and Test in Europe Conference (DATE) 2027.\\ This is an initial author version. The final paper will appear in the conference proceedings.}}}

}
    
\begin{document}

\title{Targeted Test Generation for Uncovering Cell-Embedded Hardware Trojans}

\author{
\IEEEauthorblockN{Raghul Saravanan\IEEEauthorrefmark{1}, Sudipta Paria\IEEEauthorrefmark{2}, Swarup Bhunia\IEEEauthorrefmark{2}, and Sai Manoj P D\IEEEauthorrefmark{1}}
\IEEEauthorblockA{\IEEEauthorrefmark{1}Department of Electrical and Computer Engineering, George Mason University, Fairfax, VA}
\IEEEauthorblockA{\IEEEauthorrefmark{2}Department of Electrical and Computer Engineering, University of Florida, Gainesville, FL\\
rsaravan@gmu.edu, sudiptaparia@ufl.edu, swarup@ece.ufl.edu, spudukot@gmu.edu}
}

\maketitle
\thispagestyle{firstpage}

\begin{abstract}
Hardware Trojans (HTs) pose a significant threat to the security and trustworthiness of integrated circuits. Traditional HT detection techniques primarily target malicious logic introduced at the Register-Transfer Level (RTL) or gate-level netlist. Recently, a new threat has emerged in which HTs are embedded within compromised standard-cell implementations, allowing the gate-level netlist to remain structurally legitimate while malicious behavior remains hidden inside the cells. Such Trojans are difficult to detect using conventional
RTL- and gate-level detection techniques, as they do not explicitly target intra-cell
behavior.
To address this challenge, we propose \cellguard, a cell-aware test-generation
framework for detecting cell-embedded HTs. \cellguard~identifies rare intra-cell
conditions and employs Boolean satisfiability (SAT) to derive feasible cell-input conditions for activation. It employs directed Automated Test Pattern Generation (ATPG) to generate design-level test patterns followed by compatibility-based pattern compaction. We evaluate \cellguard~across a diverse set of
benchmark designs. Experimental results demonstrate an average Trojan coverage
of 97.6\%, substantially outperforming random simulation, test generation, and existing HT detection techniques under the evaluated threat model for cell-embedded HTs. 
\end{abstract}


\vspace{-1.25em}
\section{Introduction}
\label{sec:intro}

The globalization of integrated circuit (IC) design and fabrication has increased reliance on third-party intellectual property (IP), electronic design automation (EDA) tools, technology libraries, and external fabrication facilities \cite{book}. Under the zero-trust model, any untrusted component in the supply chain constitutes a potential vector for adversarial tampering or malicious modification. Hardware Trojans (HTs) represent one such threat in which malicious modifications are introduced into a hardware design to alter its intended functionality under specific trigger conditions. HTs are typically designed to remain dormant during normal operation and activate only under rare conditions that are unlikely to occur during conventional functional or manufacturing tests \cite{tehranipoor2010survey,hwt_background}. 
Thus, such Trojans evade conventional functional verification and formal verification when their malicious behavior is not captured by the specified verification properties \cite{Mukherjee2022HardwareTrojan,formal_tj_det,clip}.
Traditional HT detection techniques assume that malicious logic is explicitly represented at the register-transfer level (RTL), gate-level netlist, or physical design abstraction. Logic-testing approaches identify rare internal conditions and generate patterns that increase their activation probability. Such techniques aim to generate test vectors that repeatedly excite low-probability internal nodes \cite{mero}, employ optimization \cite{mero_2,det}, satisfiability solving \cite{tarmac}, or ATPG \cite{latent,tarmac_2} to improve the activation of rare trigger conditions. Although effective under the respective assumed threat models, these methods fundamentally rely on their trigger conditions and payload logic being explicitly represented within the design abstraction at RTL or gate-level.

Recent works have exposed a different attack surface: the standard-cell library itself. Instead of inserting additional Trojan gates into the synthesized design, an adversary can embed malicious functionality inside a standard-cell implementation \cite{libtrap,cling_arxiv}. The compromised cell retains its nominal interface and functionality for ordinary input conditions but produces malicious behavior under carefully selected rare conditions. Consequently, synthesis can produce a structurally legitimate gate-level netlist even though selected mapped cells contain hidden malicious functionality. This threat violates an implicit assumption of conventional netlist-level HT analysis: each mapped standard-cell instance is assumed to faithfully implement the functionality defined by its library specifications/model.  Detecting such Trojans requires test generation below the conventional gate-level abstraction. Random or functional test patterns can exercise readily reachable intra-cell behaviors but have a low probability of activating carefully selected rare trigger conditions. As a result, certain internal conditions inside the cell may remain unexercised even after extensive simulation, providing an opportunity for cell-embedded Trojans to remain dormant. The central challenge is, therefore, to efficiently explore intra-cell behaviors while selectively directing test-generation effort toward hard-to-reach internal conditions required to activate cell-embedded Trojans.

\begin{table*}[!ht]
\centering
\caption{Comparison of Hardware Trojan Detection Methodologies}
\label{tab:ht_methodology_comparison}
\resizebox{\textwidth}{!}{%
\begin{tabular}{llllccc}
\toprule
\textbf{Methodology} & \textbf{Feedback Metric} & \textbf{Test Generation} & \textbf{Target Objective} & \textbf{Abstraction} & \textbf{Intra-Cell Behavior?} & \textbf{Cell-Embedded HTs?} \\
\midrule
Random testing & Functional response & Random/constrained & Unintended circuit behavior & RTL/Gate-level & No & No \\
Statistical \cite{mero,mero_2} & Rare-net activity & Random/heuristic & Rare nodes/conditions activation & Gate-level & No & No \\
ATPG-based \cite{latent,tarmac_2} & Activation/observability & Directed & SCOAP-based trigger conditions & Gate-level & No & No \\
Clique-based \cite{tarmac} & Rare-event satisfiability & SAT/SMT-based & Simultaneous rare-trigger activation & Gate-level & No & No \\
ML-based \cite{gnn4tj,vipr} & Learned HT features & None/external & Trojan classification/localization & RTL/Gate-level & No & No \\
\hline
\textbf{\cellguard} (ours) & \textbf{Intra-cell rareness} & \begin{tabular}[c]{@{}l@{}}\textbf{Input activation + direc-}\\ \textbf{ted ATPG + compaction}\end{tabular} & \begin{tabular}[c]{@{}l@{}}\textbf{Uncover intra-cell rare conditions}\\ \textbf{and activation}\end{tabular} & \textbf{Gate-level} & \textbf{Yes} & \textbf{Yes} \\
\bottomrule
\end{tabular}%
}
\end{table*}

\textbf{Proposed Work and Key Contributions:} In this paper, we present \cellguard, a cell-aware test-generation
framework for detecting Trojans embedded within standard-cell implementations. \cellguard~performs intra-cell rareness analysis to
identify rare and hard-to-reach internal nets that may conceal Trojan trigger
conditions. The identified internal nets are subsequently targeted through
directed test generation. At the cell level, SAT derives feasible input conditions for activating the targeted intra-cell nets. These conditions are subsequently translated into top-level test patterns using directed ATPG on the mapped gate-level design. The generated compatible patterns are further compacted by \cellguard~through conflict analysis to reduce the overall test-set size.
By bridging intra-cell target identification with design-level test generation, \cellguard~systematically exercises rare internal conditions that are otherwise hidden below the standard-cell abstraction. In summary, our key contributions are as follows:
\begin{itemize}
\item We present \cellguard, a cell-aware test-generation methodology that identifies rarely exercised intra-cell conditions and translates them into design-level tests using SAT-based analysis and directed ATPG. A conflict-based compaction scheme further reduces the generated test set by merging compatible patterns.
\item We develop an automated detection flow that applies the generated patterns to Trojan-infected standard-cell implementations and evaluates Trojan activation and observable detection, enabling quantitative analysis of test effectiveness against cell-embedded HTs.
\item We evaluate \cellguard~across benchmark designs of varying size/complexity and multiple cell-embedded HT configurations, demonstrating high Trojan coverage with a compact set of generated test patterns.
\end{itemize}

\section{Background and Motivation}
\label{sec:background}

In this section, we provide background on conventional hardware Trojan (HT) detection techniques, followed by an overview of cell-embedded HTs and the assumed threat model.

\subsection{Conventional Hardware Trojan Detection Techniques}

\begin{figure}[!htbp]
\centering
\subfloat[]{\includegraphics[width=0.49\columnwidth]{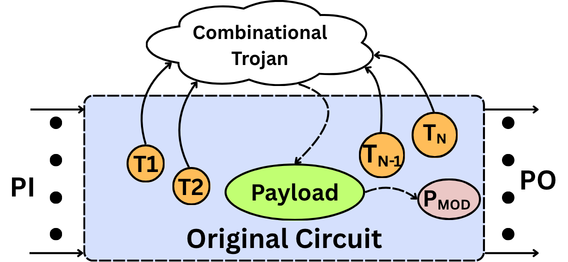}
\label{fig:combtroj}}
\subfloat[]{\includegraphics[width=0.49\columnwidth]{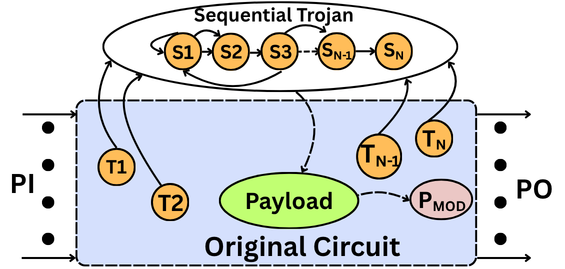}
\label{fig:seqtroj}}
\caption{Generic Hardware Trojan structures: (a) combinational; (b) sequential.}%
\label{fig:Tr_comb_and_seq}%
\end{figure}

Hardware Trojans (HTs) are malicious circuit modifications designed to alter functionality, leak sensitive information, or compromise the reliability of an integrated circuit. A typical HT consists of a trigger and a payload, as illustrated in Figure~\ref{fig:Tr_comb_and_seq}. Figure~\ref{fig:combtroj} shows a combinational Trojan, where the payload is activated by a specific combination of trigger signals, while Figure~\ref{fig:seqtroj} shows a sequential Trojan, where activation depends on a sequence of trigger events \cite{tehranipoor2010survey}. To evade functional verification and manufacturing test, stealthy HTs commonly employ rare trigger conditions that have a low probability of occurring during normal operation.

Traditional HT detection therefore focuses on generating test patterns that increase the likelihood of activating such rare conditions and propagating their effects to observable outputs. Random and constrained-random testing \cite{test_2,test_3} provide broad functional exploration but are inefficient for extremely rare trigger conditions. Statistical approaches, such as MERO~\cite{mero,mero_2}, improve activation probability by repeatedly exciting low-activity internal nodes. Directed ATPG-based techniques~\cite{latent,tarmac_2} exploit circuit controllability and observability to generate patterns for difficult-to-activate conditions. Side-Channel analysis \cite{side_channel_1,side_channel_3} relies on physical parameters such as path delay or power, but remains inadequate if the Trojan impact is minimal and masked by process variations.  Clique-based approaches, such as TARMAC~\cite{tarmac}, model compatible rare events and target their simultaneous activation to improve the likelihood of exercising unknown multi-signal Trojan triggers. Alternatively, ML-based approaches~\cite{gnn4tj,ml_1,vipr} use structural or behavioral features to classify or localize potentially malicious logic. 
Table~\ref{tab:ht_methodology_comparison} summarizes representative HT detection methodologies, which predominantly target structures or behaviors visible at the RTL or gate level and do not explicitly model malicious functionality embedded within standard-cell implementations. \cellguard~addresses this gap by shifting the test-generation objective from netlist-visible trigger conditions to input conditions exercised at individual standard-cell instances to uncover cell-embedded Trojans.

\begin{figure}[!ht]
\centering
\includegraphics[width=0.95\columnwidth]{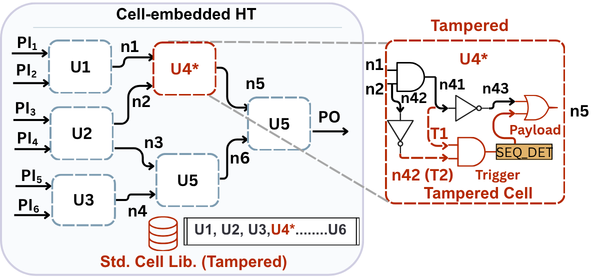}
\caption{Overview of a cell-embedded HT. The Trojan is embedded within the compromised cell \(U4^*\), where intra-cell nets \(T_1\) and \(T_2\) form the trigger condition for activating the malicious payload. }
\label{fig:celltj}

\end{figure}

\subsection{Cell-Embedded Hardware Trojans}

A synthesized gate-level design consists of cell instances selected from a
standard-cell library. As illustrated in Figure~\ref{fig:celltj}, the
example design consists of cell instances $U1$--$U5$, driven by primary
inputs (PIs) and producing a primary output (PO). Conventional verification
assumes that each mapped cell faithfully implements its specified
functionality. Traditional HTs are typically constructed using nets visible
in the gate-level design, such as $n1$--$n6$ in Figure~\ref{fig:celltj},
to realize the Trojan trigger and payload. A compromised standard-cell
library, however, violates this trust assumption. Recent studies
\cite{libtrap,cling_arxiv} have demonstrated that malicious functionality
can instead be embedded within the internal implementation of standard cells.

As shown in Figure~\ref{fig:celltj}, $U4^{*}$ represents a compromised
cell containing a cell-embedded HT. The Trojan trigger is constructed using
intra-cell nets $T_1$ and $T_2$, and the resulting malicious behavior is
confined within the cell implementation. Importantly, embedding the Trojan
within $U4^{*}$ does not require altering the connectivity of the mapped
design. The gate-level netlist can therefore retain the same cell interface,
inputs, output, and surrounding connections, while the Trojan trigger and
payload remain hidden within the compromised cell.

\subsection{Assumed Threat Model}

Consistent with prior work on cell-embedded HTs~\cite{libtrap,cling_arxiv,cling}, we consider a zero-trust IC supply chain in which the standard-cell library provided by a third-party vendor is untrusted and may contain maliciously modified cell implementations. 

\begin{itemize}
    \item \textit{Adversary capability:} Can embed malicious trigger and payload logic within selected cells while preserving their interface (same input/output ports) and expected functionality under normal operation.
    \item \textit{Trust boundary:} The RTL design and synthesized gate-level netlist are trusted, while the underlying standard-cell implementations are untrusted. We assume white-box access to cell implementations, including internal logic.
    \item \textit{Detection objective:} Generate test patterns that activate hidden malicious behavior and propagate its effects to observable outputs.
\end{itemize}

\section{Proposed Methodology}
\label{sec:methodology}

\begin{figure}[!htbp]
\centering
\includegraphics[width=0.99\columnwidth]{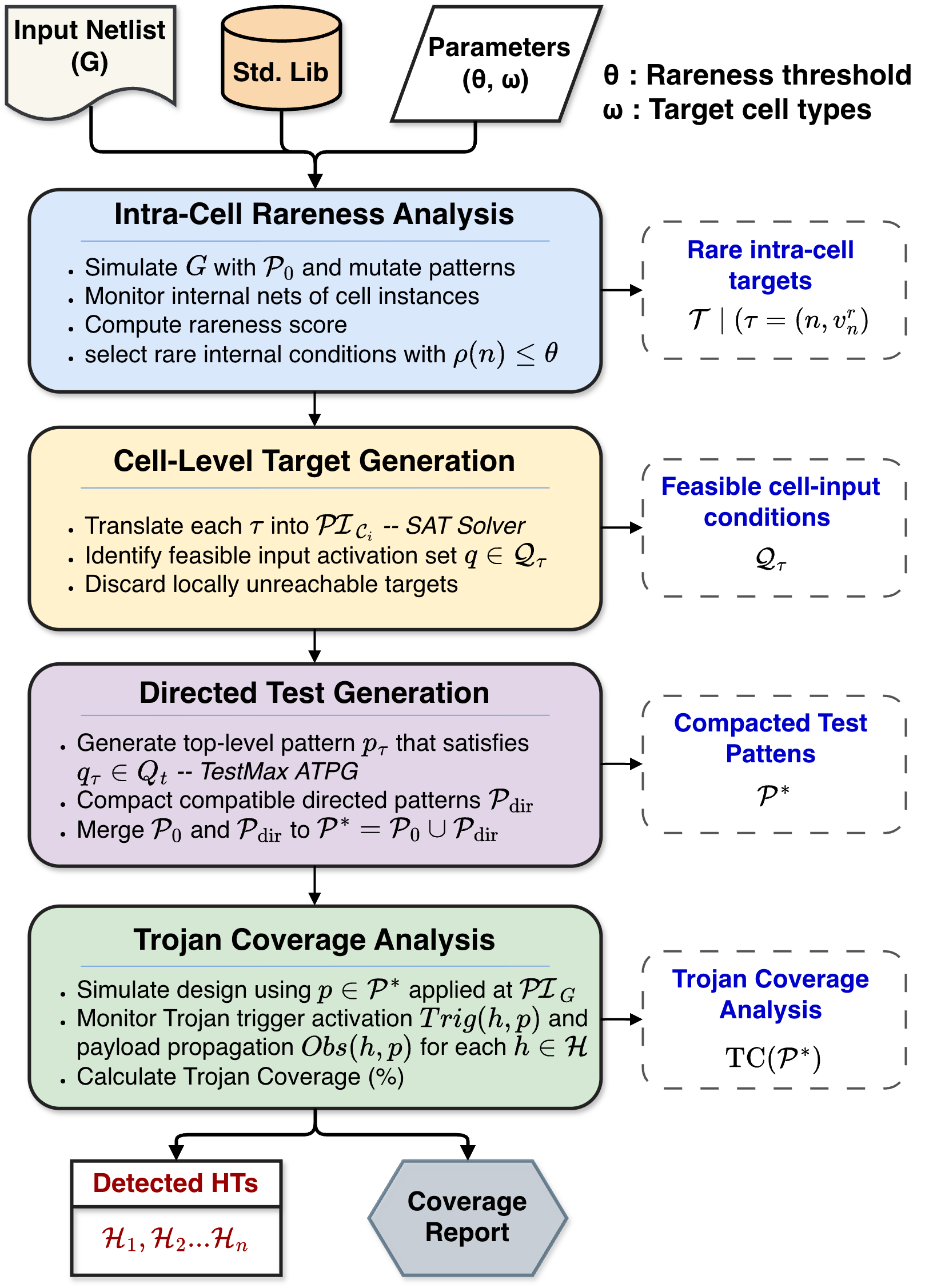}
\caption{Overall workflow of \cellguard~through intra-cell analysis, target translation, directed test generation and compaction, and coverage analysis.}
\label{fig:proposed}
\end{figure}

The overall workflow of \cellguard~for detecting cell-embedded HTs is illustrated in Figure~\ref{fig:proposed} and summarized in
Algorithm~\ref{alg:cellguard}. 
The proposed flow consists of four major stages:
\textit{\circled{1} Intra-Cell Rareness Analysis,
\circled{2} Cell-Level Target Generation,
\circled{3} Directed Test Generation, and
\circled{4} Trojan Coverage Analysis}.

Given a mapped gate-level design \(G\), let $\mathcal{C}={C_1,C_2,\ldots,C_n}$ denote the set of mapped standard-cell instances, and \(\mathcal{PI}_G\) and \(\mathcal{PO}_G\) denote the primary inputs and outputs, respectively. For each cell instance \(C_i\in\mathcal{C}\), \(\mathcal{N}^{\mathrm{int}}_{C_i}\) denotes the set of intra-cell nets exposed by its simulation model. \cellguard~takes an initial test set \(\mathcal{P}_0\) and configuration parameters \(\{\theta,\omega\}\), where \(\theta\) specifies the rareness threshold for identifying rarely exercised intra-cell conditions, and \(\omega\) specifies the cell types and distribution considered for directed test generation. \cellguard~identifies rare intra-cell conditions, translates them into feasible cell-input constraints, and employs directed pattern generation to produce top-level test patterns that establish these conditions at their corresponding cell instances. The resulting test set \(\mathcal{P}^{*}\) is subsequently evaluated for cell-embedded Trojan detection.

\subsection{Intra-Cell Rareness Analysis}
\label{subsec:rare_analysis}

\cellguard~identifies rare intra-cell conditions to be considered as candidate test generation targets.
The initial pattern set $\mathcal{P}_0$ is constructed from a small set of randomly generated seed patterns. Each seed is iteratively perturbed using bit-, byte-, and window-level (8-32) mutations to explore diverse input configurations. Mutated patterns are retained when they induce new or increased switching activity within the intra-cell implementations. The resulting patterns are combined to form $\mathcal{P}_0$ and used in the logic simulation of $G$.
For an internal net
$n \in \mathcal{N}^{\mathrm{int}}_{C_i}$, the empirical probability of
observing the logic value $v \in \{0,1\}$ is

\begin{equation}
    \hat{p}_{n}(v)
    =
    \frac{1}{|\mathcal{P}_0|}
    \sum_{p \in \mathcal{P}_0}
    \mathbb{I}[n(p)=v],
\label{eq:activity_probability}
\end{equation}
where $\mathbb{I}[\cdot]$ denotes the indicator function. The rare logic
value and its corresponding rareness score are defined as
\begin{equation}
    v_n^{r}
    =
    \arg\min_{v\in\{0,1\}}
    \hat{p}_{n}(v),
    \qquad
    \rho(n)
    =
    \min_{v\in\{0,1\}}
    \hat{p}_{n}(v).
\label{eq:rareness}
\end{equation}

An intra-cell condition is selected as a target when
$\rho(n)\leq\theta$. The resulting target set is
\begin{equation}
\mathcal{T}=
\bigcup_{C_i\in\mathcal{C}}
\left\{
\tau=(n,v_n^{r})
\mid
n\in\mathcal{N}^{\mathrm{int}}_{C_i},
\ \rho(n)\leq\theta
\right\}.
\label{eq:target_set}
\end{equation}
Thus, each target $\tau$ specifies an internal net and the rare logic
value to be exercised.

Every cell in the candidate target set does not necessarily indicate a compromised cell, as benign instances containing rare intra-cell conditions may also be selected, resulting in false positives during candidate identification. However, such cases are very limited ($< 1-2\%$) and primarily introduce additional test generation targets rather than false HT detections. Consequently, they do not directly affect Trojan coverage, which requires both activation of an actual HT trigger and propagation of its malicious effect to an observable output.

\begin{algorithm}[!htbp]
\caption{\cellguard: Test Generation for detecting cell-embedded HTs}
\label{alg:cellguard}
\footnotesize
\begin{algorithmic}[1]

\STATE \textbf{Input:} Mapped netlist $G$, initial patterns
$\mathcal{P}_0$, parameters {$\theta$, $\omega$}

\STATE \textbf{Output:} Final test set $\mathcal{P}^{*}$,
Trojan coverage $\mathrm{TC}$

\STATE $\mathcal{T},
\mathcal{P}_{\mathrm{A}}
\leftarrow \emptyset$

\STATE $\mathcal{A}
\leftarrow
\textsc{LogicSim}(G,\mathcal{P}_0)$ $\rhd$ \circledsmall{1} Intra-cell rareness analysis
\FOR{each $C_i\in\mathcal{C}$} 
    \STATE $\mathcal{T}_{C_i}
    \leftarrow
    \textsc{RareConditionAnalysis}
    (C_i,\mathcal{A},\theta)$

    \STATE $\mathcal{T}
    \leftarrow
    \mathcal{T}\cup\mathcal{T}_{C_i}$
\ENDFOR

$\rhd$ \circledsmall{2} Cell-level target generation
\FOR{each $\tau\in\mathcal{T}$}
    \STATE $C_i\leftarrow\textsc{Instance}(\tau)$

    \IF{$\textsc{Type}(C_i)\in\omega$}

        \STATE $\mathcal{Q}_{\tau}
        \leftarrow
        \textsc{CellTarget}
        (\textsc{Type}(C_i),\tau)$

        \IF{$\mathcal{Q}_{\tau}\neq\emptyset$} 
            \STATE $p_{\tau}
            \leftarrow
            \textsc{DirectedTestGen}
            (G,C_i,\mathcal{Q}_{\tau})$ $\rhd$ \circledsmall{3} Directed Test Generation

            \IF{$p_{\tau}\neq\emptyset$}
                \STATE $\mathcal{P}_{\mathrm{A}}
                \leftarrow
                \mathcal{P}_{\mathrm{A}}\cup\{p_{\tau}\}$
            \ENDIF

        \ENDIF
    \ENDIF
\ENDFOR

\STATE $\mathcal{P}_{\mathrm{dir}}
\leftarrow
\textsc{CompatiblePatternsCompaction}
(\mathcal{P}_{\mathrm{A}},G,\mathcal{T})$

\STATE $\mathcal{P}^{*}
\leftarrow
\mathcal{P}_0\cup\mathcal{P}_{\mathrm{dir}}$

\STATE $\mathrm{TC} \leftarrow
\textsc{TrojanCoverage}(G,\mathcal{P}^{*})$
\hspace{0.1cm}$\rhd$ \circledsmall{4} Trojan coverage analysis

\STATE \textbf{return} $\mathcal{P}^{*}, \mathrm{TC}$

\end{algorithmic}
\end{algorithm}

\subsection{Cell-Level Target Generation}
\label{subsec:cell_target_generation}

Unlike ATPG-based HT detection \cite{tarmac_2,latent}, the identified targets are internal to standard-cell implementations and are not directly addressable in the mapped netlist. \cellguard~therefore translates each target into one or more input conditions at
$\mathcal{PI}_{C_i}$.
For a cell type $\ell$, let $F_{\ell}(\mathbf{x},\mathbf{z},\mathbf{y})$
denote the Boolean representation of its cell implementation, where
$\mathbf{x}$, $\mathbf{z}$, and $\mathbf{y}$ denote the cell inputs,
internal variables, and outputs, respectively. For target $\tau=(n,v_n^{r})$, a SAT solver determines the feasible
cell-input activation set
\begin{equation}
\mathcal{Q}_{\tau}=
\left\{
\mathbf{x}\ \middle|\
\exists\,\mathbf{z},\mathbf{y}:
F_{\ell}(\mathbf{x},\mathbf{z},\mathbf{y})
\land (n=v_n^{r})
\right\}.
\label{eq:cell_sat}
\end{equation}

Each $q\in\mathcal{Q}_{\tau}$ therefore represents a cell-boundary input
condition capable of activating the targeted internal condition. If
$\mathcal{Q}_{\tau}=\emptyset$, the target is classified as locally
unreachable and is excluded from subsequent design-level test generation. Since instances of the same cell type share the same cell-level Boolean
behavior, the corresponding SAT formulation can be reused across instances
mapped to the same cell type.

\subsection{Directed Test Generation}
\label{subsec:directed_test_generation}

The cell-input conditions generated in the previous stage are subsequently
used as objectives for design-level test generation. For each target
$\tau$ associated with candidate instance $C_i$, \cellguard~identifies a
top-level pattern $p$ using Synopsys TestMax ATPG that establishes at least one feasible condition
$q\in\mathcal{Q}_{\tau}$ at the inputs of $C_i$:
\begin{equation}
    p
    \Longrightarrow
    \mathbf{x}_{C_i}=q,
    \qquad
    q\in\mathcal{Q}_{\tau}.
\label{eq:design_constraint}
\end{equation}

\cellguard~employs directed test generation on the mapped design $G$ to
generate a top-level pattern $p_{\tau}$ that establishes a feasible
condition $q\in\mathcal{Q}_{\tau}$ at the inputs of $C_i$. Unreachable
targets are discarded, while successful patterns are added to
$\mathcal{P}_{A}$. The optional parameter $\omega$ restricts test
generation to cell types $\ell(C_i)\in\omega$; otherwise, all supported
cell types are considered.

To reduce the test-set size, \cellguard~performs compatibility-based
compaction over the generated patterns. For two partially specified
patterns $p_a,p_b\in\{0,1,X\}^{|\mathcal{PI}_G|}$, where $X$ denotes a
don't-care, a conflict occurs when they assign opposite specified values
to any primary input:

\begin{equation}
\begin{split}
    \mathrm{Conflict}(p_a,p_b)
    =
    \bigvee_{j=1}^{|\mathcal{PI}_G|}
    \big[
    &p_a[j]\neq X
    \land p_b[j]\neq X \\
    &\land p_a[j]\neq p_b[j]
    \big].
\end{split}
\label{eq:pattern_conflict}
\end{equation}

Patterns with $\mathrm{Conflict}(p_a,p_b)=0$ are compatible and are
merged by preserving their specified assignments, allowing a single
pattern to exercise multiple intra-cell targets. The resulting compacted
directed-pattern set is denoted by $\mathcal{P}_{\mathrm{dir}}$. The final
test set is
\begin{equation}
\mathcal{P}^{*}=
\mathcal{P}_0\cup\mathcal{P}_{\mathrm{dir}}.
\label{eq:final_patterns}
\end{equation}

\subsection{Trojan Coverage Analysis}
\label{subsec:trojan_coverage}

In the final stage, \cellguard~evaluates the generated test set
$\mathcal{P}^{*}$ through logic simulation of the HT-infected mapped
design. Each pattern $p \in \mathcal{P}^{*}$ is applied at the primary
inputs $\mathcal{PI}_G$, while the activation and output propagation of
the cell-embedded HTs are monitored. An HT is considered \emph{detected}
only when the applied test pattern activates its trigger condition and
the resulting malicious effect propagates to at least one observable
primary output in $\mathcal{PO}_G$. Let $\mathcal{H}$ denote the set of cell-embedded HTs under evaluation.
For an HT $h \in \mathcal{H}$ and test pattern $p$, let
$\mathrm{Trig}(h,p)$ indicate whether the trigger condition of $h$ is
activated, and let $\mathrm{Obs}(h,p)$ indicate whether the resulting
malicious effect is observable at $\mathcal{PO}_G$. The Trojan coverage
is then defined as
\begin{equation}
    \footnotesize \mathrm{TC}(\mathcal{P}^{*})
    =
    \frac{
        \left|
        \left\{
        h \in \mathcal{H}
        \;\middle|\;
        \exists p \in \mathcal{P}^{*} :
        \mathrm{Trig}(h,p)
        \land
        \mathrm{Obs}(h,p)
        \right\}
        \right|
    }{
        |\mathcal{H}|
    }
    \times 100\%.
\label{eq:trojan_coverage}
\end{equation}
This metric captures both the ability of the generated patterns to activate hidden
cell-level trigger conditions and the observability of the resulting
malicious behavior at the design boundary.

\section{Experimental Results}
\label{sec:results}

In this section, we present the experimental setup, benchmarks, and evaluation results demonstrating the effectiveness of the proposed \cellguard~framework for detecting cell-embedded Trojans.

\subsection{Experimental Setup}

All experiments were conducted on a Red Hat Enterprise Linux (RHEL) 8.8 server
equipped with an AMD EPYC processor and 512\,GB of RAM. We use Synopsys
TestMAX ATPG \cite{synopsys_testmax} for design-level test generation, Cadence Xcelium \cite{Cadence-Xcelium} for logic
simulation, and the SAT solver provided by \textit{PySAT} \cite{pysat} for cell-level target generation. We have used a modified version of the gscl45nm library to insert cell-embedded HTs. For each HT, the trigger is formed using sequence detector, and the payload inverts the original cell output upon activation. Similar
to prior works such as TARMAC \cite{tarmac} and TGRL \cite{tgrl}, we assume full-scan access for
sequential circuits. We evaluate \cellguard~on a diverse set of benchmarks,
as summarized in Table~\ref{tab:trojan_patterns}, spanning different design sizes
and complexities to assess its scalability and effectiveness.

\subsection{Trojan Coverage Evaluation}

Table~\ref{tab:trojan_patterns} summarizes the Trojan coverage and the number of
test patterns generated by \cellguard~under two $\omega$ configurations (A and B).
Configuration A considers Trojans embedded within a single cell type, whereas
configuration B considers the Trojans across multiple cell types.
Across all evaluated benchmarks, \cellguard~achieves high Trojan coverage,
ranging from 95.7\% to 99.1\%. Configuration A includes a larger number of
Trojan instances, reaching 518 for PicoRV32, whereas configuration B evaluates
fewer Trojans distributed across a more diverse set of cell types. Despite
this diversity, higher coverage is observed under configuration B for all
benchmarks. For s35392, for example, Trojan coverage increases from 96.4\% to
98.7\%, while the number of generated patterns decreases from 258 to 154.
Similar trends are observed for DES and MD5, where coverage increases from
97.4\% to 99.1\% and from 95.7\% to 98.0\%, respectively.

\begin{table}[!ht]
\centering
\caption{Trojan coverage and generated test pattern count across eight benchmarks under different cell-embedded HT configurations.}
\label{tab:trojan_patterns}
\resizebox{0.99\columnwidth}{!}{%
\begin{tabular}{cccccc}
\toprule
\textbf{Design\nlbs} & \textbf{\#Gates} & \textbf{$\omega^\bigstar$} & \textbf{\#Trojans} & \textbf{Trojan Cov. (\%)} & \textbf{\#Patterns} \\
\midrule

\multirow{2}{*}{\makecell{c7552 \\ \textit{(ISCAS-85)\footnotemark[1]}}}
& \multirow{2}{*}{3513}
& A & 48 & 97.9 & 247 \\
& & B & 33 & 100 & 187 \\

\midrule

\multirow{2}{*}{\makecell{s35392 \\ \textit{(ISCAS-89)}\footnotemark[1]}}

& \multirow{2}{*}{4736}
& A & 72 & 98.6 & 258 \\
& & B & 24 & 100 & 154 \\

\midrule

\multirow{2}{*}{\makecell{AES \\ \textit{(MIT-CEP)}\footnotemark[2]}}
& \multirow{2}{*}{17170}
& A & 186 & 98.9 & 671 \\
& & B & 97 & 99 & 465 \\

\midrule

\multirow{2}{*}{\makecell{DES \\ \textit{(MIT-CEP)}\footnotemark[2]}}
& \multirow{2}{*}{3179}
& A & 72 & 100 & 282 \\
& & B & 22 & 100 & 142 \\

\midrule

\multirow{2}{*}{\makecell{SHA \\ \textit{(MIT-CEP)}\footnotemark[2]}}
& \multirow{2}{*}{7309}
& A & 91 & 97.8 & 456 \\
& & B & 81 & 98.7 & 315 \\

\midrule

\multirow{2}{*}{\makecell{MD5 \\ \textit{(MIT-CEP)}\footnotemark[2]}}
& \multirow{2}{*}{5357}
& A & 68 & 97 & 363 \\
& & B & 40 & 98 & 298 \\

\midrule

\multirow{2}{*}{\makecell{PicoRV32 \\ \textit{(RISC-V)}\footnotemark[3]}}
& \multirow{2}{*}{53215}
& A & 518 & 97 & 2351 \\
& & B & 426 & 98 & 1872 \\

\midrule

\multirow{2}{*}{\makecell{MIPS \\ \textit{(RISC-V)}\footnotemark[4]}}
& \multirow{2}{*}{17491}
& A & 359 & 96 & 1526 \\
& & B & 282 & 98 & 1443 \\

\bottomrule
\end{tabular}
}
\footnotesize\\
\raggedright
{\vspace{1.5mm}
$\nlbs$All designs are synthesized using modified gscl45nm library containing cell-embedded HTs.\\
$\bigstar$~$\omega$ configurations: A $\rightarrow$ single cell type; B $\rightarrow$ multiple cell types.}\\
{Note: The rareness threshold is fixed at $\theta=0.15$ for all evaluated designs.}
\end{table}

The number of generated patterns is primarily determined by the identified
intra-cell targets and their design-level controllability. Consequently, the
larger processor benchmarks require substantially more patterns. Under
configuration B, \cellguard~generates 1,872 and 1,443 patterns for PicoRV32
and MIPS, respectively, while achieving 98.0\% Trojan coverage for both
designs. 
Although Configuration B assumes HTs across multiple cell types, this diversity does not directly translate to a larger test set, as compatible intra-cell targets across different cell types can be activated by the same compacted test pattern.
These results demonstrate that \cellguard~can effectively translate rare intra-cell
conditions into design-level test patterns and achieve high detection coverage
across different cell-embedded HT configurations and design complexities.

\begin{table*}[!ht]
\centering
\caption{Comparison of Trojan coverage (\%) and generated test patterns of 
\cellguard{} against random simulation, ATPG-based fault simulation, LATENT \cite{latent}, and DETERRENT \cite{det}.}
\label{tab:cellguard_comparison}
\resizebox{0.99\textwidth}{!}{%
\begin{tabular}{c cc cc cc cc cc}
\toprule

\multirow{2}{*}{\textbf{Design}} &
\multicolumn{2}{c}{\textbf{Random Simulation\blzs}} &
\multicolumn{2}{c}{\textbf{TestMAX} \cite{synopsys_testmax}} &
\multicolumn{2}{c}{\textbf{LATENT} \cite{latent}} &
\multicolumn{2}{c}{\textbf{DETERRENT} \cite{det}} &
\multicolumn{2}{c}{\textbf{\cellguard}~\textit{(this work)}} \\

\cmidrule(lr){2-3}
\cmidrule(lr){4-5}
\cmidrule(lr){6-7}
\cmidrule(lr){8-9}
\cmidrule(lr){10-11}

&
\#Patterns & Tj. Cov. (\%) &
\#Patterns & Tj. Cov. (\%) &
\#Patterns & Tj. Cov. (\%) &
\#Patterns & Tj. Cov. (\%) &
\#Patterns & Tj. Cov. (\%) \\

\midrule

c7552
& 3742 & 0.0
& 146  & 0.0
& 5684 & $<$10.0
& 5910 & $<$1.0
& 310  & 97.8 \\

s35392
& 5183 & 0.0
& 318  & 0.0
& 1596 & $<$5.0
& 6    & 0.0
& 343  & 98.4 \\

AES
& 7416 & 0.0
& 527  & 0.0
& 4824 & $<$1.0
& --   & --
& 519  & 97.2 \\

DES
& 2861 & 0.0
& 163  & 0.0
& 2342 & $<$5.0
& --   & --
& 368  & 98.8 \\

SHA
& 6327 & 0.0
& 284  & 0.0
& 5188 & $<$1.0
& --   & --
& 486  & 98.1 \\

MD5
& 4519 & 0.0
& 231  & 0.0
& 3546 & $<$1.0
& --   & --
& 461  & 96.9 \\

PicoRV32
& 9137 & 0.0
& 1084 & 0.0
& T/O* & 0.0
& --   & --
& 954  & 96.4 \\

MIPS
& 7683 & 0.0
& 614  & 0.0
& 6776 & $<$1.0
& 1304 & $<$1.0
& 937  & 97.5 \\

\midrule

\textbf{Avg.}
& \textbf{5859} & \textbf{0.0\%}
& \textbf{421}  & \textbf{0.0\%}
& \textbf{4280} & \textbf{$\le3\%$}
&  \textbf{2407} & \textbf{$\le1\%$}
& \textbf{547} & \textbf{97.6\%} \\

\bottomrule
\end{tabular}%
}
\footnotesize
\raggedright
\vspace{0.75mm}
\blzs\text{Simulation using Cadence Xcelium;} \hspace{5mm} *T/O: Time-out; \hspace{5mm}-- : Not reported or not available; \\
Note: Averages are computed only over benchmarks with available results. Missing or timed-out results are excluded rather than treated as zero.
\end{table*}

\begin{figure*}[!b]
    \centering

    \includegraphics[width=0.24\textwidth]{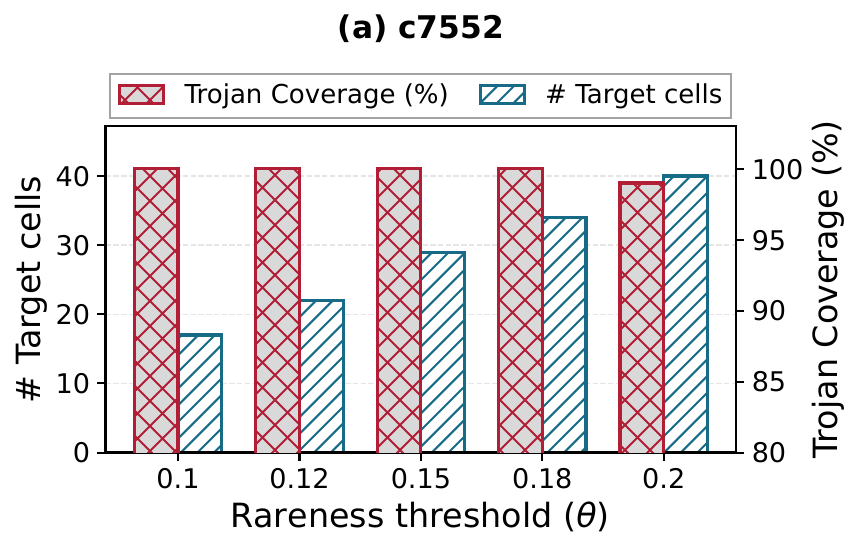}
    \hfill
    \includegraphics[width=0.24\textwidth]{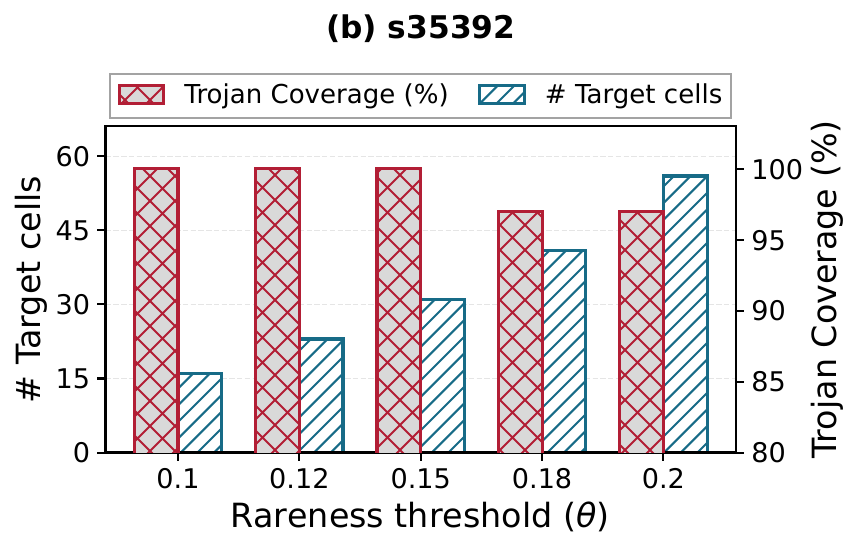}
    \hfill
    \includegraphics[width=0.24\textwidth]{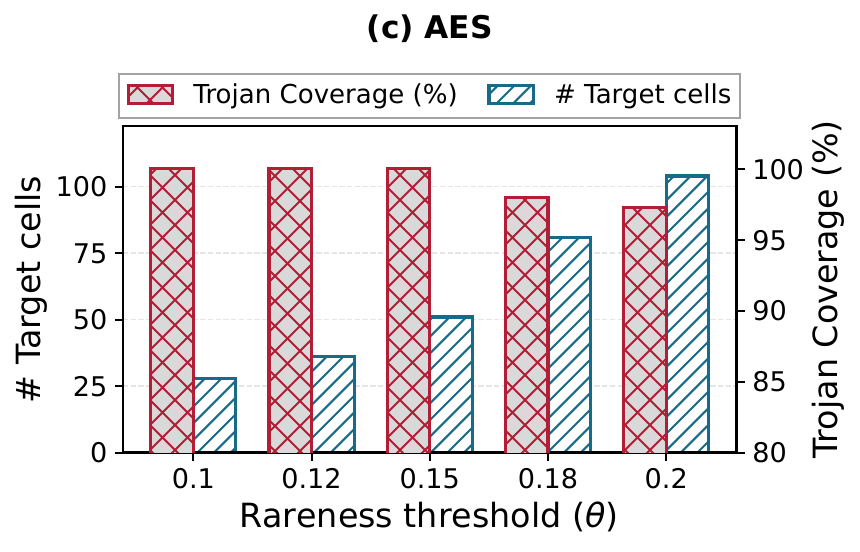}
    \hfill
    \includegraphics[width=0.24\textwidth]{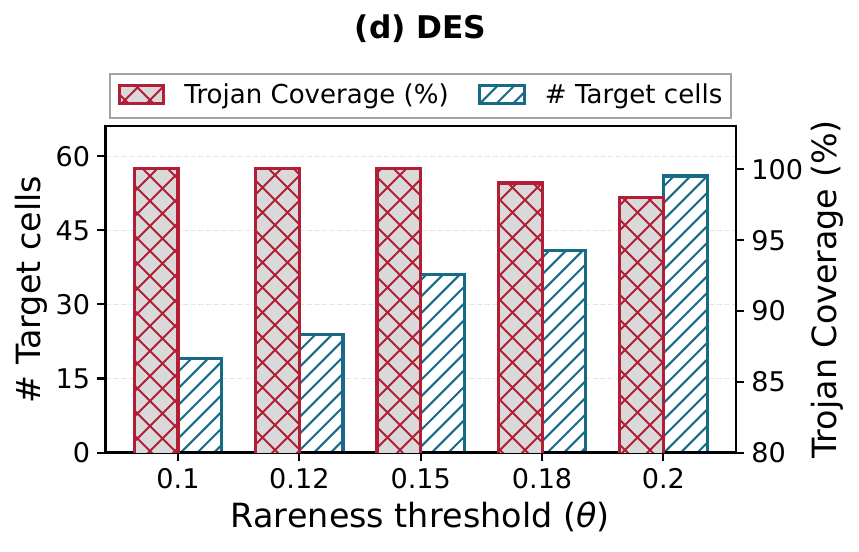}

    \vspace{2mm}

    \includegraphics[width=0.24\textwidth]{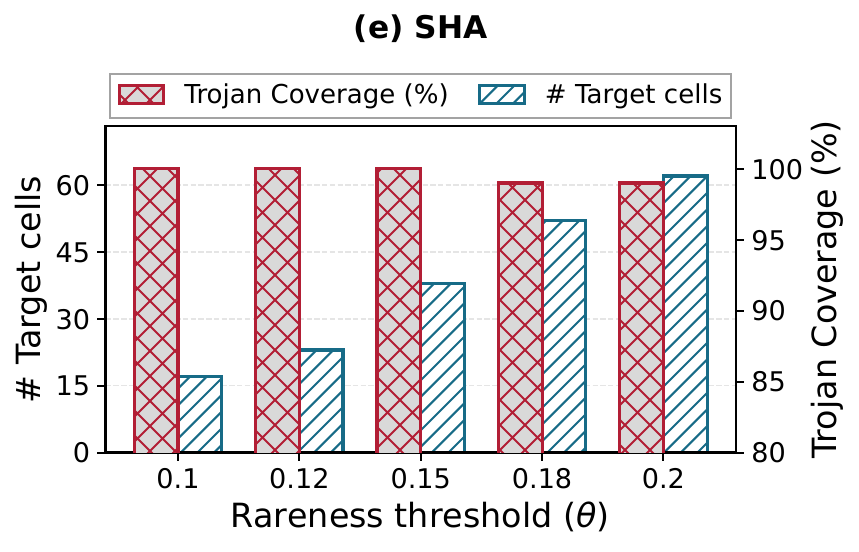}
    \hfill
    \includegraphics[width=0.24\textwidth]{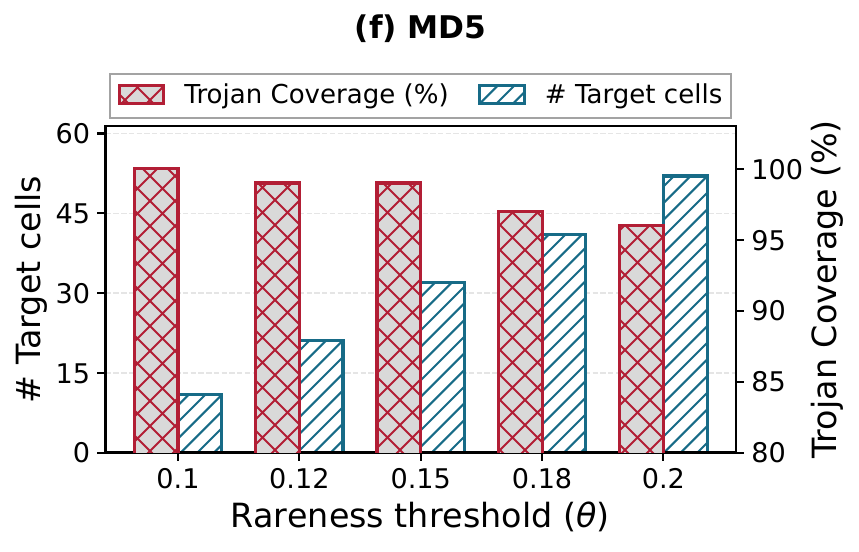}
    \hfill
    \includegraphics[width=0.24\textwidth]{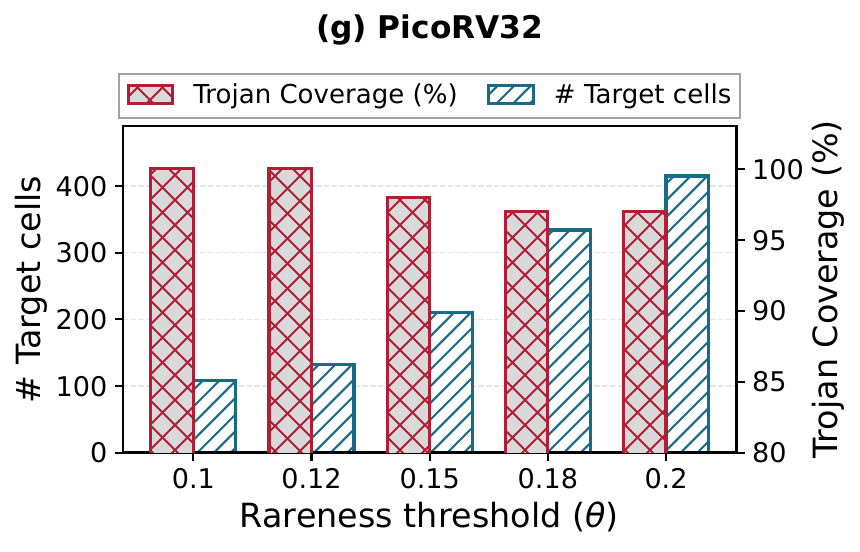}
    \hfill
    \includegraphics[width=0.24\textwidth]{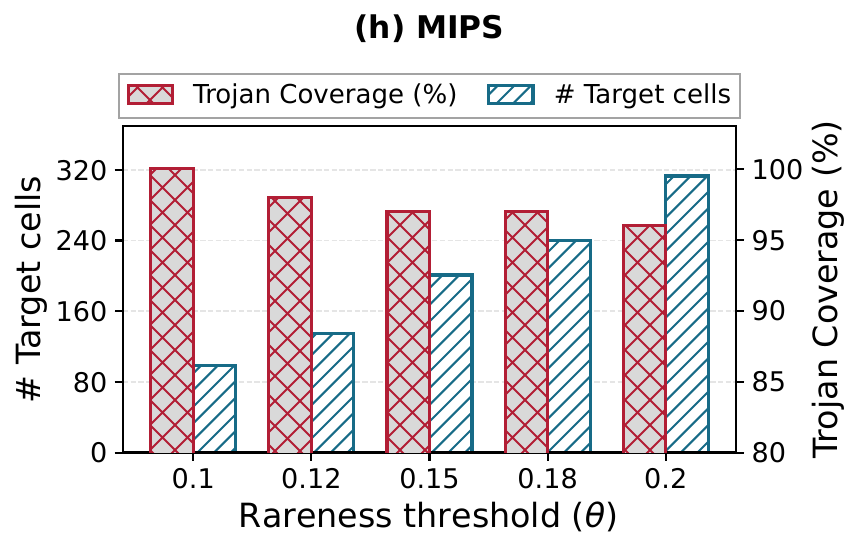}
    \caption{Impact of the intra-cell rareness threshold ($\theta$) on the
    number of identified target cells and Trojan coverage (\%) across the
    evaluated benchmark designs.}
    \label{fig:threshold_analysis}
\end{figure*}

\footnotetext[1]{https://ddd.fit.cvut.cz/www/prj/Benchmarks/}
\footnotetext[2]{https://github.com/mit-ll/CEP}
\footnotetext[3]{https://github.com/yosyshq/picorv32}
\footnotetext[4]{https://opencores.org/projects}

\subsection{Comparing Trojan Coverage against prior techniques}

Table~\ref{tab:cellguard_comparison} compares the Trojan coverage and test set
size of \cellguard~against random simulation, commercial ATPG using Synopsys
TestMAX \cite{synopsys_testmax}, LATENT~\cite{latent}, and DETERRENT~\cite{det}. \cellguard~uses \(\theta=0.2\) and \(\omega=\) Config. B for comparative evaluation. For TestMAX,
patterns are generated using the default \texttt{run\_atpg} configuration,
with the test set size determined automatically by the tool. For LATENT \cite{latent}, the test patterns generated for the evaluated benchmarks were provided by the respective authors.
For DETERRENT \cite{det}, the netlists and reported test patterns for AES, DES, SHA, MD5, and PicoRV32 were unavailable at the time of evaluation. Therefore,
it is evaluated only on benchmarks for which both the generated
patterns and corresponding netlists were available; unavailable results are
marked by ``--'' in Table~\ref{tab:cellguard_comparison}.

As outlined in Table~\ref{tab:cellguard_comparison}, the results demonstrate 
the effectiveness of \cellguard~in detecting cell-embedded Trojans by explicitly targeting intra-cell conditions. Existing Trojan detection and test generation techniques achieve very low Trojan coverage because their generated test patterns operate at the cell-boundary 
level and do not explicitly target the intra-cell behavior of mapped cells.
Random simulation and TestMAX ATPG fail to activate the cell-embedded Trojan triggers across all evaluated benchmarks, resulting in 0\% Trojan coverage, as shown in Table~\ref{tab:cellguard_comparison}. LATENT achieves limited Trojan coverage, remaining below 10\% across all evaluated benchmarks, while DETERRENT achieves less than 1\% coverage on the evaluated designs. LATENT achieves limited non-zero coverage because its gate-level test patterns can incidentally produce the cell-input combinations required to activate some intra-cell Trojan triggers, despite not explicitly targeting them. In contrast, \cellguard~explicitly identifies and targets rare intra-cell conditions, achieving an average Trojan coverage of 97.6\% across all evaluated benchmarks, including complex processor designs such as PicoRV32 and MIPS. These results demonstrate the effectiveness and scalability of \cellguard~for detecting cell-embedded Trojans across varying design sizes and complexities.

\begin{tcolorbox}
\textit{Note:} The comparison reflects different target granularities: \cellguard~explicitly targets intra-cell logic, whereas conventional HT-detection techniques target gates and interconnects in the netlist, resulting in expectedly lower coverage of cell-embedded HTs.
\end{tcolorbox}

\subsection{Impact of Rareness Threshold ($\theta$)}

We further evaluate the impact of the rareness threshold $\theta$ on Trojan coverage of \cellguard~in Figure~\ref{fig:threshold_analysis} (a-h), where $\theta$ is varied from
0.10 to 0.20. The threshold determines which intra-cell conditions are
classified as rare and selected for targeted test generation. As $\theta$
increases, more intra-cell conditions satisfy the rareness criterion,
resulting in an increase in the number of target cells.
Despite this increase, \cellguard~maintains
consistently high Trojan coverage, with less than 2\% decrease across the
evaluated threshold range. This trend is also observed for the larger designs such as 
PicoRV32 and MIPS, indicating that \cellguard~maintains high Trojan detection
coverage across different rareness thresholds.

\section{Discussion}
\label{sec:discussion}

\subsection{Scope and Limitations}

\cellguard~is specifically designed for \emph{cell-embedded} HTs whose trigger or payload logic is concealed within standard-cell implementations while preserving the cell interface and mapped netlist connectivity. Consequently, \cellguard~is not intended as a universal HT detector. Trojans introduced explicitly at the RTL or gate-level netlist can be addressed using existing structural, formal \cite{formal_tj_det,formal_ver_tj}, ATPG-based \cite{latent,tarmac_2}, side-channel analysis \cite{side_channel_1,side_channel_3}, or ML-based techniques \cite{gnn4tj,ml_1,det,covert,trojan_ml_tutorial} without requiring intra-cell analysis. Additionally, HTs whose activation depends exclusively on analog, physical, environmental, or temporal effects may not be adequately represented by the Boolean intra-cell conditions considered by \cellguard~and hence remain outside the scope of this work.

\subsection{Distinction from Conventional Test Generation Approaches}

Unlike conventional ATPG or SAT/SMT-based HT detection \cite{latent,tarmac,tarmac_2}, which targets conditions represented at the gate-level netlist, \cellguard~targets conditions hidden within standard-cell implementations. Although \cellguard~employs SAT and ATPG, its objective differs as SAT solver translates an intra-cell target into feasible cell-input conditions, while directed ATPG maps these conditions to top-level test patterns. \cellguard~is also distinct from fuzzing, which typically relies on iterative mutation and runtime feedback for coverage-guided exploration \cite{fuzzing_survey}. Instead, \cellguard~explicitly targets identified intra-cell conditions and deterministically resolves their cell- and design-level controllability.

\subsection{Applicability and Extensions}

\cellguard~is applicable to gate level netlists mapped to a standard-cell library from either a trusted or untrusted vendor, where intra-cell behavior can be modeled and translated into cell-input activation conditions. The framework does not require prior knowledge of the compromised cell type or location; however, it assumes white-box access to related library files. Future extensions will incorporate timing or transistor-level conditions and physical-design information to address broader classes of cell-embedded HTs.

\section{Conclusion}
\label{sec:conclusion}

We presented \cellguard, a cell-aware test generation framework for detecting
hardware Trojans embedded within standard cells. We provided new insights that detecting these Trojans presents unforeseen challenges since they are hard to excite using trigger conditions at cell inputs. 
\cellguard~combines intra-cell rareness analysis, SAT-based activation, and directed ATPG followed by compaction
to generate design-level patterns targeting conditions hidden below the
standard-cell abstraction. The resultant approach provides high coverage for detecting cell-embedded Trojans at modest test pattern count, as shown for combinational and sequential benchmark designs. The approach is scalable across design sizes and flexible for various standard cell libraries. Our future work will focus on further improving Trojan coverage, minimizing test pattern counts, and extending it to other Trojan models, including analog and layout-level Trojans.

\section*{Acknowledgment}

This work was partially supported by the Commonwealth Cyber Initiative, an investment in the
advancement of cyber R\&D, innovation, and workforce development. For more information about
CCI, visit www.cyberinitiative.org.

The authors acknowledge support from the Purdue Center for Secure Microelectronics Ecosystem - CSME\#210205.

\bibliographystyle{IEEEtran}
\bibliography{IEEEabrv,references}

\end{document}